\ifx\pdftexversion\undefined\else\pdfoutput=1\fi
\documentclass[twocolumn]{aastex701}
\usepackage{amsmath}
\usepackage{booktabs}
\usepackage[T1]{fontenc}
\usepackage{lmodern}
\usepackage{xurl}
\usepackage{graphicx}

\newcommand{\kms}{\ensuremath{\mathrm{km\,s^{-1}}}}
\newcommand{\uas}{\ensuremath{\mu\mathrm{as\,yr^{-1}}}}
\newcommand{\masyr}{\ensuremath{\mathrm{mas\,yr^{-1}}}}
\newcommand{\halpha}{\ensuremath{\mathrm{H}\alpha}}

\shorttitle{Local Group Massive Stars in Gaia-CRF4}
\shortauthors{Mitra \& Cao}

\begin{document}

\title{Local Group Massive-Star Contamination in \textit{Gaia} DR4 (\textit{Gaia}-CRF4): Reference-Frame Spin Bias, Dust Mimicry, and Spurious H$\alpha$ Redshifts in M31 and M33}

\author[orcid=0000-0002-9436-8871,gname=Ayan,sname=Mitra]{Ayan Mitra}
\altaffiliation{Equal contribution.}
\affiliation{Center for AstroPhysical Surveys at NCSA and Department of Astronomy, University of Illinois Urbana-Champaign, Urbana, IL 61801, USA}
\affiliation{National Center for Supercomputing Applications, University of Illinois Urbana-Champaign, Urbana, IL 61801, USA}
\email[show]{ayan@illinois.edu}

\author[orcid=0000-0001-6028-0583,gname=Phuong,sname=Cao]{Phuong M. Cao}
\altaffiliation{Equal contribution.}
\affiliation{National Center for Supercomputing Applications, University of Illinois Urbana-Champaign, Urbana, IL 61801, USA}
\affiliation{Coordinated Science Laboratory, University of Illinois Urbana-Champaign, Urbana, IL 61801, USA}
\email[show]{pcao3@illinois.edu}

\correspondingauthor{Ayan Mitra, Phuong M. Cao}

\begin{abstract}
Evolved massive stars in nearby galaxies can mimic distant quasars in optical and mid-infrared surveys, contaminating the celestial reference frame. Auditing all 632 \textit{Gaia} Data Release~4 (DR4) \texttt{FrameRotatorSource} spin calibrators inside $r < 2.0^\circ$ of M31 and $r < 1.0^\circ$ of M33 against archival spectroscopy, AllWISE photometry, and \texttt{M31M33Members} yields three results: (i)~17 spectroscopically confirmed M31 and M33 massive stars and compact \ion{H}{2} regions (9 in M31, 8 in M33; $G = 16.96$--$19.42$, including Hubble--Sandage variable M33~Var~A, warm hypergiants, red supergiants, a WN11 Wolf--Rayet star, and nine candidate Luminous Blue Variables) plus 3 photometric red supergiants carry \texttt{used\_\allowbreak for\_\allowbreak reference\_\allowbreak frame\_\allowbreak spin = True} in \textit{Gaia}-CRF4, with 23.5\% (4/17) newly added since \textit{Gaia}-CRF3; (ii)~100\% (13/13) of CRF3-inherited stars entered via AllWISE selection (93.3\%, 14/15 have circumstellar-dust $W1 - W2 > 0.70$), and 70.6\% (12/17) receive spurious \texttt{qso\_candidates} redshifts on discrete \halpha\ aliases ($z = 1.34$, $2.45$, $4.34$, $6.38$) despite 64.7\% (11/17) carrying \texttt{classlabel\_dsc = star}; and (iii)~conversely, \texttt{M31M33Members} assigns $P > 0.90$ to 19 spectroscopically confirmed background quasars ($z = 0.073$--$2.840$). Inside M33 ($r < 0.50^\circ$, $N = 48$), bright ($G < 19$) $P_{\rm star} > 0.5$ spin calibrators are $189\times$ overdense ($p = 1.84\times10^{-14}$), and the 8 confirmed stars supply 71.5\% of the right-ascension weight, biasing the local proper-motion zero-point to $(+48.3 \pm 11.7, +27.9 \pm 11.0)\,\uas$ ($p = 8.50\times10^{-6}$); removing only those 8 stars restores $(-6.3 \pm 22.0, +7.3 \pm 21.4)\,\uas$ ($p = 0.905$).
\end{abstract}


\section{Introduction}\label{sec:intro}

\begin{figure*}[t]
\centering
\includegraphics[width=0.96\textwidth]{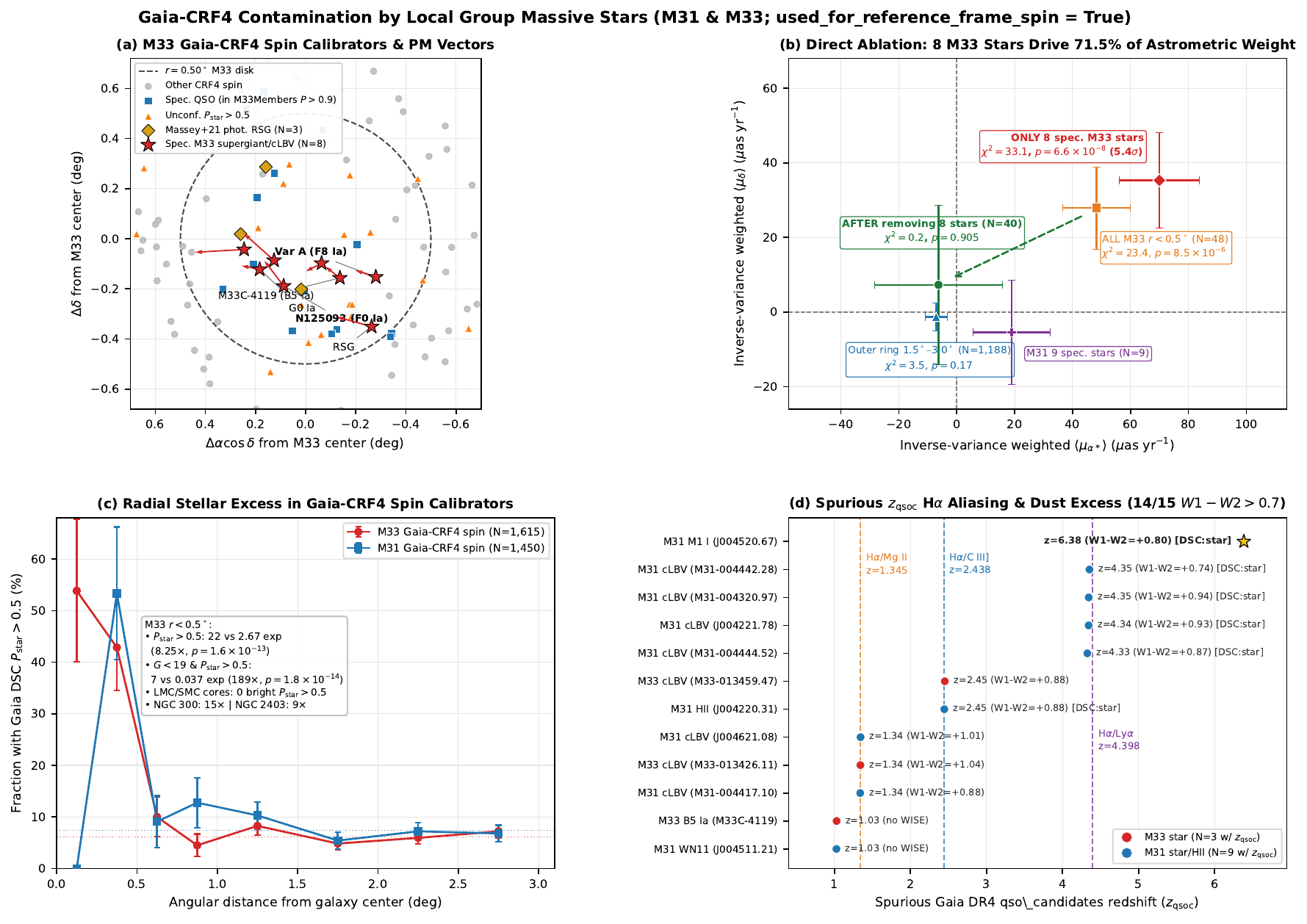}
\caption{\textbf{Confirmed M31 and M33 massive stars bias the local \textit{Gaia}-CRF4 spin frame and cluster on \halpha\ redshift aliases.} (a)~M33 \textit{Gaia}-CRF4 spin calibrators showing the 8 confirmed M33 stars (red) and proper-motion vectors. (b)~Direct ablation inside M33 ($r < 0.50^\circ$): removing only those 8 stars collapses the $4.5\sigma$ offset ($p = 8.50\times10^{-6}$) to zero ($p = 0.905$), matching the outer control ring ($1.5^\circ$--$3.0^\circ$). (c)~Radial $P_{\rm star} > 0.5$ fraction in M33 and M31 versus outer baselines. (d)~Spurious \texttt{qso\_candidates} redshifts ($z_{\rm qsoc}$) for 12 confirmed stars against theoretical \halpha\ aliases.\label{fig:audit}}
\end{figure*}

Luminous evolved stars in resolved galaxies beyond 400\,kpc can pass astrometric quasar filters and bias the optical celestial reference frame along extragalactic lines of sight. In \textit{Gaia} Data Release~4 (DR4; \citealt{GaiaDR4_2026}), our audit of 632 official \textit{Gaia}-CRF4 spin calibrators across M31 and M33 identifies 17 spectroscopically confirmed massive stars and compact \ion{H}{2} regions carrying \texttt{used\_\allowbreak for\_\allowbreak reference\_\allowbreak frame\_\allowbreak spin = True} (Figure~\ref{fig:audit}). These contaminants include Hubble--Sandage variable M33~Var~A (\textit{Gaia} DR4~303285713994358144, F8\,Ia warm hypergiant; \citealt{HubbleSandage1953,Humphreys2014}), M31 red supergiant LGGS~J004520.67+414717.3 (375299022625189120, M1\,I; \citealt{Massey2009}), M33 warm hypergiant N125093 (303361515875309184, F0--F2\,Ia, $v_{\rm obs} = -165.6\,\kms$; \citealt{Drout2012}), and M31 Wolf--Rayet star LGGS~J004511.21+420521.7 (387318948162718720, WN11; \citealt{Massey2016}). Each star sits inside a galactic disk where circumstellar dust, optical emission lines, and sub-$0.1\,\masyr$ systemic proper motions defeat photometric and astrometric quasar screens simultaneously.

\textit{This paper presents a direct ablation demonstration of a local \textit{Gaia}-CRF4 reference-frame bias driven by extragalactic massive stars across M31, M33, and nearby galaxies out to 3.6\,Mpc. We expose an astrometric blind spot beyond 400\,kpc where stellar contamination worsened in DR4, diagnose a universal triple-fault injection mechanism with discrete \halpha\ redshift aliasing, and expose bidirectional failure in DR4's \texttt{M31M33Members} table.}

Extragalactic astrometry depends on background quasars in \textit{Gaia}-CRF3 and \textit{Gaia}-CRF4 \citep{GaiaCRF3_2022,GaiaDR4_2026} to tie HST, JWST, Roman, and \textit{Gaia} proper motions of M31 and M33 to an inertial frame \citep{VanderMarel2019,Salomon2021}. Earlier reference-frame audits (CRF2/CRF3) screened bright stellar contamination against Milky Way foreground stars and the Magellanic Clouds, where systemic proper motions ($1.4$--$1.9\,\masyr$) easily trigger zero-motion filters. Beyond 400\,kpc, however, \textit{Gaia}-CRF4 enters an astrometric blind spot: at M31 ($d \approx 772$\,kpc) and M33 ($d \approx 859$\,kpc), systemic proper motions drop below $0.1\,\masyr$ ($0.03$--$0.06\,\masyr$) and parallaxes fall to $\approx 0.001$\,mas, allowing evolved massive stars to pass astrometric quasar cuts cleanly. Without spectroscopic vetting or galactic disk masks, mid-infrared selection cuts such as $W1 - W2 \ge 0.5$--$0.8$ \citep{Stern2012,Secrest2015} fail because warm circumstellar dust shells around hypergiants, candidate Luminous Blue Variables (cLBVs), and red supergiants (RSGs) occupy the same mid-infrared color wedge as active galactic nuclei (AGNs).

\begin{figure*}[t]
\centering
\includegraphics[width=0.96\textwidth]{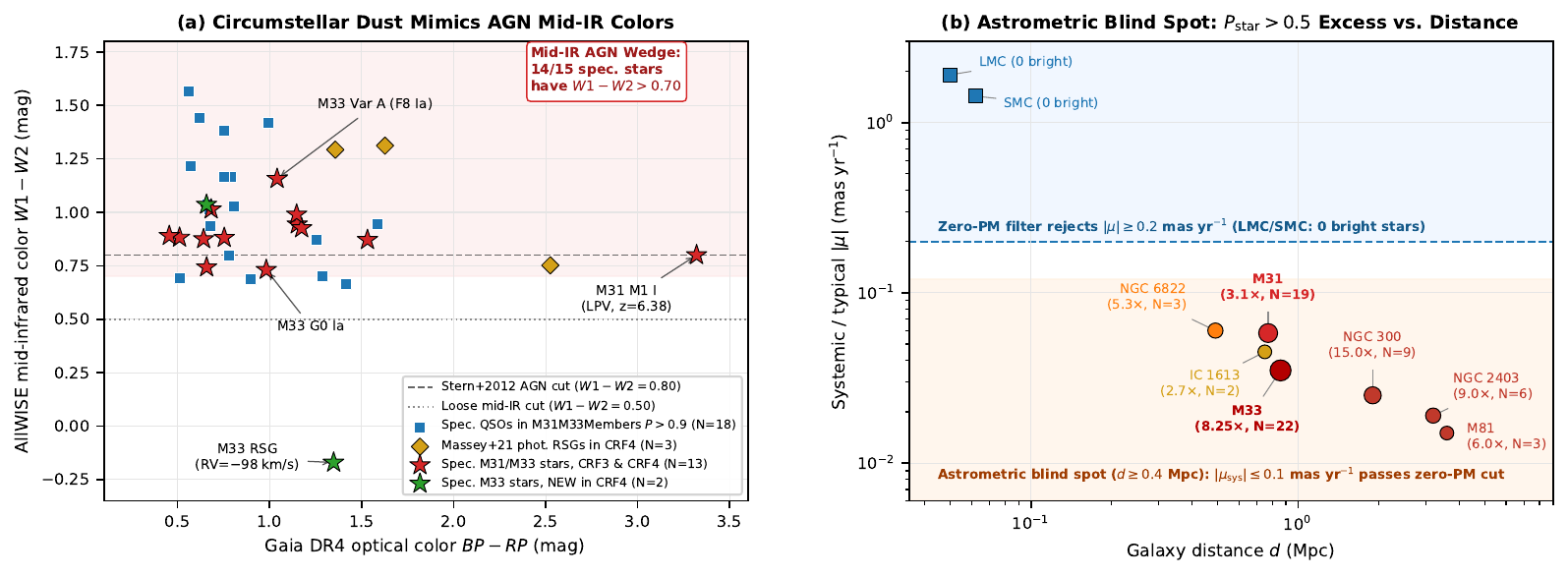}
\caption{\textbf{Circumstellar dust mimicry and the sub-$0.1\,\masyr$ astrometric blind spot drive massive-star leakage into \textit{Gaia}-CRF4.} (a)~AllWISE $W1 - W2$ versus \textit{Gaia} DR4 $BP - RP$ for confirmed M31/M33 stars (red inherited from CRF3, green new in CRF4), photometric RSGs (yellow), and 18 WISE-detected confirmed quasars in \texttt{M31M33Members} $P > 0.90$ (blue); 93.3\% (14/15) of confirmed stars sit in the $W1 - W2 > 0.70$ AGN wedge. (b)~Systemic proper motion versus galaxy distance showing clean LMC/SMC rejection ($|\mu| > 1.4\,\masyr$) versus persistent excesses across M31, M33, NGC~6822, IC~1613, NGC~300, NGC~2403, and M81 ($d \ge 0.49$\,Mpc).\label{fig:mech}}
\end{figure*}

\noindent\textbf{Key Findings.} Our audit of \textit{Gaia} DR4 \texttt{FrameRotatorSource}, \texttt{GaiaCRF4}, \texttt{M31M33Members}, and \texttt{QsoCandidates} establishes four results:
\begin{itemize}
\item \emph{Direct ablation of local \textit{Gaia}-CRF4 spin bias beyond 400\,kpc:} Inside M33 ($r < 0.50^\circ$, $N = 48$), bright ($G < 19$) $P_{\rm star} > 0.5$ calibrators are $189\times$ overdense ($p = 1.84\times10^{-14}$), and 8 confirmed massive stars carry 71.5\% of the right-ascension weight, pulling the local zero-point by $(+55.4 \pm 12.3, +29.2 \pm 11.6)\,\uas$ relative to the outer ring ($62.6\,\uas$ 2D magnitude; $\chi^2 = 26.4$, $p = 1.83\times10^{-6}$, $4.8\sigma$; $p = 8.50\times10^{-6}$ vs.\ zero). Removing those 8 stars collapses the offset to zero ($p = 0.905$; \S\ref{sec:ablation}, Figure~\ref{fig:audit}, Table~\ref{tab:cones}).
\item \emph{Contamination worsened in \textit{Gaia} DR4 ($+23.5\%$ newly promoted):} Across M31 and M33, 17 confirmed massive stars and \ion{H}{2} regions (9 M31, 8 M33) plus 3 photometric RSGs carry \texttt{used\_\allowbreak for\_\allowbreak reference\_\allowbreak frame\_\allowbreak spin = True}. Four (23.5\%) were newly promoted (\texttt{in\_crf3 = False}), including M31 WN11 387318948162718720 and M33 RSG 303274443998994304, which has photospheric colors ($W1 - W2 = -0.17$) and a $145.53\,\mathrm{d}$ DR4 \texttt{EpochPhotometry} pulsation yet entered via DR3 AGN variability mislabeling despite \texttt{classprob\_\allowbreak dsc\_\allowbreak combmod\_\allowbreak star = 0.99993} (\S\ref{sec:stars}, \S\ref{sec:triple}, Table~\ref{tab:stars}).
\item \emph{Universal triple-fault pipeline failure and \halpha\ aliasing out to 3.6\,Mpc:} The blind spot reproduces across M31's $D_{25}$ disk ($122\times$ at $G < 19.5$, $p = 3.44\times10^{-18}$, $\langle\mu_\delta\rangle = -52.6 \pm 16.9\,\uas$), NGC~6822 ($5.3\times$), NGC~300 ($15.0\times$), NGC~2403 ($9.0\times$), and M81 ($6.0\times$), with zero bright LMC/SMC contaminants. Dust mimicry drives 100\% (13/13) of CRF3-inherited stars via AllWISE (93.3\%, 14/15 with $W1 - W2 > 0.70$); 70.6\% (12/17) get spurious \texttt{qso\_candidates} redshifts despite 64.7\% (11/17) carrying \texttt{classlabel\_dsc = star}; and 10 lock onto discrete \halpha\ aliases ($z \approx 1.34$, $2.45$, $4.34$), plus M31 M1\,I RSG 375299022625189120 at $z = 6.385$ (\S\ref{sec:ablation}--\ref{sec:mechanism}, Figures~\ref{fig:audit} and~\ref{fig:mech}).
\item \emph{Bidirectional failure in DR4's \texttt{M31M33Members} catalog:} Among 94 overlaps with $P > 0.90$, \texttt{M31M33Members} assigns $P > 0.90$ to 19 confirmed background quasars ($z = 0.073$--$2.840$; 15 M33, 4 M31; 18 in the spin frame), while assigning $P < 0.002$ to 8 of 9 confirmed M31 stars in \textit{Gaia}-CRF4 (\S\ref{sec:reverse}, Table~\ref{tab:qsos}).
\end{itemize}

\noindent\textbf{Contributions and Impacts.} This work informs \textit{Gaia} DPAC DR5 reference-frame vetting and extragalactic proper-motion studies tying HST, JWST, and Roman astrometry to \textit{Gaia}-CRF4 quasars behind nearby galaxies. We release vetted 20-star and 19-quasar tables (\S\ref{sec:stars}), separate local ($55\,\uas$) from global ($< 0.01\,\uas$) spin bias (\S\ref{sec:ablation}), diagnose the triple-fault injection pathways (\S\ref{sec:triple}), and specify an operational DR5 mitigation protocol (\S\ref{sec:mitigation}).

\section{Data and Spectroscopic Cross-Match}\label{sec:data}

We combined a full-table \textit{Gaia} DR4 inner join with wide-field cone queries around M31, M33, and eight comparison galaxies. First, joining all 147,252 rows of \texttt{gaiadr4.m31\_m33\_members} against all 1,883,052 rows of \texttt{gaiadr4.frame\_rotator\_source} on 64-bit \texttt{source\_id} yields 255 overlapping sources (251 with \texttt{used\_\allowbreak for\_\allowbreak reference\_\allowbreak frame\_\allowbreak spin = True}, including 94 with $P_{\max} > 0.90$, of which 92 are spin calibrators). Only two overlaps carry \texttt{used\_\allowbreak for\_\allowbreak reference\_\allowbreak frame\_\allowbreak orientation = True} (381436904551687680 at $P_{\rm M31} = 4.6\times10^{-4}$ and 368693152469045248 at $P_{\rm M31} = 3.4\times10^{-7}$); \texttt{gaiadr4.gaia\_\allowbreak crf4\_\allowbreak external\_\allowbreak names} confirms both are genuine ICRF3 VLBI radio quasars (ICRF~J003736.7+393811 and ICRF~J003824.8+413706).

Second, because bright M31 stars can drop out of high-$P$ bins of \texttt{M31M33Members}, we queried ESA \textit{Gaia} DR4 TAP for all \texttt{FrameRotatorSource} rows joined to \texttt{gaia\_source} within $3.0^\circ$ of M33 ($N = 1{,}624$; 1,615 spin calibrators) and $3.5^\circ$ of M31 ($N = 1{,}454$; 1,450 spin calibrators). We also pulled spin-calibrator cones around the LMC ($r < 6.0^\circ$), SMC ($r < 4.5^\circ$), NGC~6822, IC~1613, NGC~300, NGC~2403, M81, and M101 ($r < 1.5^\circ$) to measure radial stellar excess across distance and systemic proper motion.

Third, we matched all 632 spin calibrators inside M31 ($r < 2.0^\circ$, $N = 435$) and M33 ($r < 1.0^\circ$, $N = 197$) within $1.5''$ against published spectroscopic catalogs of Local Group massive stars: the Local Group Galaxies Survey (LGGS; \citealt{Massey2016}, 6,452 rows), the M31/M33 luminous-star catalog of \citet{Humphreys2014} (168 rows), the M33 supergiant radial-velocity survey of \citet{Drout2012} (1,327 rows), the M31 RSG survey of \citet{Massey2009} (882 rows), and the M31/M33 RSG catalog of \citet{Massey2021} (8,556 rows). To identify true quasars and trace provenance, we cross-matched the same 632 sources against Milliquas~v8 \citep{Flesch2023}, SDSS DR16Q \citep{Lyke2020}, AllWISE, \texttt{gaiadr4.gaia\_crf4}, \texttt{gaiadr4.gaia\_\allowbreak crf4\_\allowbreak external\_\allowbreak names}, \texttt{gaiadr3.agn\_cross\_id}, \texttt{gaiadr4.qso\_candidates}, and \texttt{gaiadr4.vari\_agn}. This spectroscopic ground truth underpins the census in \S\ref{sec:stars}.

\section{Massive Stars in \textit{Gaia}-CRF4 and Quasars in \texttt{M31M33Members}}\label{sec:stars}

\subsection{Spectroscopically Confirmed M31 and M33 Stars in the ICRF4 Spin Frame}\label{sec:stars_sub}

Cross-matching the 632 M31 and M33 \textit{Gaia}-CRF4 spin calibrators identifies 17 spectroscopically confirmed Local Group evolved massive stars and compact \ion{H}{2} regions (9 in M31 and 8 in M33; $G = 16.96$--$19.42$), plus 3 \citet{Massey2021} photometric RSG candidates in M33 (Table~\ref{tab:stars}). All 20 objects carry \texttt{in\_crf4 = True} and \texttt{used\_\allowbreak for\_\allowbreak reference\_\allowbreak frame\_\allowbreak spin = True} in \textit{Gaia} DR4 and appear in \texttt{gaiadr4.qso\_candidates}. Each spectroscopic match agrees within $0.03''$--$0.61''$ in position and in optical magnitude ($G$ versus $V$).

\begin{table*}[t]
\centering
\fontsize{6.6pt}{7.8pt}\selectfont
\setlength{\tabcolsep}{2.1pt}
\caption{M31 and M33 Massive Stars and \ion{H}{2} Regions Officially Used in the \textit{Gaia}-CRF4 Spin Frame (\texttt{used\_\allowbreak for\_\allowbreak reference\_\allowbreak frame\_\allowbreak spin = True}) \label{tab:stars}}
\begin{tabular}{llrrrrrclllrl}
\toprule
\texttt{source\_id} & Gal & $G$ & $BP\!-\!RP$ & $W1\!-\!W2$ & $\mu_{\alpha*}$ & $\mu_\delta$ & CRF3 & LGGS / Name & Spec. Type (RV) & DSC & $z_{\rm qsoc}$ & Vari \\
\midrule
\multicolumn{13}{l}{\textit{Spectroscopically confirmed M31 massive stars and compact \ion{H}{2} region ($N = 9$; 100\% inside elliptical $D_{25}$ disk)}} \\
375299022625189120 & M31 & 16.96 & 3.32 & $+0.80$ & $0.000$ & $-0.064$ & Y & J004520.67+414717.3 & M1\,I RSG (M09/M16) & star & 6.385 & LPV \\
369279230824554112 & M31 & 16.98 & 0.51 & $+0.88$ & $-0.003$ & $+0.068$ & Y & M31-004417.10 & cLBV / \ion{Fe}{2} em. (H14) & quasar & 1.340 & \nodata \\
369281666068607872 & M31 & 17.68 & 1.53 & $+0.87$ & $+0.042$ & $-0.015$ & Y & M31-004444.52 & F0\,Ia hypergiant / cLBV & star & 4.326 & \nodata \\
375332759593218432 & M31 & 17.88 & 0.68 & $+1.01$ & $+0.146$ & $+0.067$ & Y & J004621.08+421308.2 & cLBV ($Mm=1$, M16) & quasar & 1.344 & \nodata \\
387318948162718720 & M31 & 18.66 & 0.49 & \nodata & $-0.001$ & $-0.055$ & \textbf{N} & J004511.21+420521.7 & WN11 WR ($Mm=1$, M16) & quasar & 1.027 & AGN \\
381299328160870272 & M31 & 18.79 & 1.15 & $+0.94$ & $+0.009$ & $+0.059$ & Y & M31-004320.97 & cLBV / \ion{Fe}{2} em. (H14) & star & 4.345 & \nodata \\
369149449796342528 & M31 & 18.99 & 0.75 & $+0.88$ & $+0.049$ & $-0.132$ & Y & J004220.31+405123.2 & Compact \ion{H}{2} (M16) & star & 2.446 & \nodata \\
369247993527095808 & M31 & 19.07 & 1.17 & $+0.93$ & $+0.045$ & $-0.314$ & Y & J004221.78+410013.4 & cLBV ($Mm=1$, M16) & star & 4.344 & \nodata \\
387312870785534336 & M31 & 19.42 & 0.66 & $+0.74$ & $-0.078$ & $+0.232$ & Y & M31-004442.28 & cLBV / \ion{Fe}{2} em. (H14) & star & 4.355 & AGN \\
\midrule
\multicolumn{13}{l}{\textit{Spectroscopically confirmed M33 massive stars ($N = 8$; 100\% inside $r < 0.50^\circ$ and $P_{\rm M33} > 0.989$)}} \\
303362890264830208 & M33 & 17.19 & 0.98 & $+0.73$ & $+0.057$ & $+0.011$ & Y & M33-013442.14 & G0\,Ia / A8\,Ia ($-142.3\,\kms$) & star & \nodata & AGN \\
303283141309227264 & M33 & 17.20 & 0.36 & \nodata & $+0.047$ & $+0.036$ & \textbf{N} & M33C-4119 & B5\,Ia supergiant (H14) & quasar & 1.029 & \nodata \\
303361515875309184 & M33 & 17.24 & 1.15 & $+0.99$ & $+0.061$ & $+0.080$ & Y & M33 N125093 & F0--F2\,Ia ($-165.6\,\kms$) & star & \nodata & \nodata \\
303274443998994304 & M33 & 17.73 & 1.35 & $-0.17$ & $+0.111$ & $+0.031$ & \textbf{N} & J013237.47+301833.9 & RSG ($-97.8\,\kms$, D12) & star & \nodata & \nodata \\
303285713994358144 & M33 & 18.26 & 1.04 & $+1.16$ & $+0.065$ & $+0.021$ & Y & \textbf{M33 Var A} & F8\,Ia hypergiant (HS53/H14) & star & \nodata & AGN \\
303369384255462912 & M33 & 18.28 & 0.64 & $+0.88$ & $+0.156$ & $-0.009$ & Y & M33-013459.47 & cLBV / \ion{Fe}{2} em. (H14) & quasar & 2.452 & AGN \\
303377458790229504 & M33 & 18.88 & 0.45 & $+0.89$ & $+0.050$ & $-0.026$ & Y & M33C-7256 & cLBV / \ion{Fe}{2} em. (H14) & star & \nodata & \nodata \\
303366837335982080 & M33 & 18.92 & 0.66 & $+1.04$ & $+0.096$ & $+0.085$ & \textbf{N} & M33-013426.11 & cLBV / \ion{Fe}{2} em. (H14) & quasar & 1.342 & \nodata \\
\midrule
\multicolumn{13}{l}{\textit{Additional \citet{Massey2021} photometric M33 RSG candidates ($N = 3$; all $P_{\rm M33} > 0.999$)}} \\
303390408117499392 & M33 & 18.54 & 1.36 & $+1.29$ & $-0.078$ & $-0.108$ & Y & J013435.19+305646.8 & Phot. RSG (M21) & star & 3.588 & \nodata \\
303364092852153984 & M33 & 19.41 & 2.53 & $+0.75$ & $-0.294$ & $+0.052$ & Y & J013355.89+302728.8 & Phot. RSG (M21) & star & \nodata & \nodata \\
303371819498287488 & M33 & 19.88 & 1.63 & $+1.31$ & $+0.236$ & $+0.026$ & \textbf{N} & J013503.32+304042.6 & Phot. RSG (M21) & star & \nodata & \nodata \\
\bottomrule
\end{tabular}
\tablecomments{Proper motions ($\mu_{\alpha*}$, $\mu_\delta$) are in $\masyr$ from \textit{Gaia} DR4. Column ``CRF3'' marks \texttt{in\_crf3} from \texttt{gaiadr4.gaia\_crf4}; bold \textbf{N} denotes sources newly promoted in \textit{Gaia}-CRF4. Columns ``DSC'', ``$z_{\rm qsoc}$'', and ``Vari'' report \texttt{classlabel\_dsc}, \texttt{redshift\_qsoc}, and \texttt{vari\_\allowbreak best\_\allowbreak class\_\allowbreak name} from \texttt{gaiadr4.qso\_candidates}. References: HS53 \citep{HubbleSandage1953}, M09 \citep{Massey2009}, D12 \citep{Drout2012}, H14 \citep{Humphreys2014}, M16 \citep{Massey2016}, M21 \citep{Massey2021}.}
\end{table*}

The 17 confirmed contaminants trace a coherent population of dusty, emission-line, and evolved massive stars: nine cLBVs or \ion{Fe}{2} emission-line stars (including M31-004444.52, an F0\,Ia hypergiant/cLBV), three yellow/warm hypergiants and supergiants (M33~Var~A, M33~N125093, and M33-013442.14), two red supergiants (M31~M1\,I and M33~J013237.47+301833.9), one hot B5\,Ia supergiant (M33C-4119), one WN11 Wolf--Rayet star (M31~J004511.21+420521.7), and one compact M31 \ion{H}{2} region (J004220.31+405123.2). Radial velocities from \citet{Drout2012} directly confirm M33 disk kinematics for M33-013442.14 ($-142.3\,\kms$ versus $-173.4\,\kms$ expected), N125093 ($-165.6\,\kms$ versus $-145.1\,\kms$), and RSG~J013237.47+301833.9 ($-97.8\,\kms$ versus $-112.1\,\kms$).

Contamination grew between \textit{Gaia}-CRF3 and \textit{Gaia}-CRF4. Thirteen confirmed stars (76.5\%) were inherited from \textit{Gaia}-CRF3 (\texttt{in\_crf3 = True}), while four (23.5\%) were newly promoted into the ICRF4 spin frame (\texttt{in\_crf3 = False}): M31 WN11 387318948162718720, M33 B5\,Ia supergiant M33C-4119 (303283141309227264), M33 RSG 303274443998994304, and M33 cLBV M33-013426.11 (303366837335982080). Four confirmed stars (M33~Var~A, M33-013459.47, M31~WN11, and M31-004442.28) also appear in \texttt{gaiadr4.vari\_agn}, showing how irregular LBV and hypergiant outbursts mimic AGN light curves.

\subsection{Reverse Contamination of \texttt{M31M33Members} by Background Quasars}\label{sec:reverse}

Contamination operates in both directions. Among the 94 \texttt{M31M33Members} $\times$ \texttt{FrameRotatorSource} overlaps with $P_{\max} > 0.90$ (47 M31, 47 M33; 92 spin calibrators), spectroscopic ground truth separates the sample into 19 spectroscopically confirmed background quasars and Seyfert galaxies at $z = 0.073$--$2.840$ (15 in M33, 4 in M31; 18 in the spin frame; Table~\ref{tab:qsos}), 15 cataloged M31/M33 stars and \ion{H}{2} regions (12 M33, 3 M31; including all 8 confirmed M33 stars, 1 confirmed M31 cLBV, and the 3 Massey+2021 RSGs), 10 photometric Milliquas~v8 X-ray/radio AGN candidates, 22 unconfirmed star-like sources ($P_{\rm star} > 0.5$), and 28 unconfirmed quasar-like sources ($P_{\rm star} \le 0.5$).

\begin{deluxetable}{llrrrrll}
\tabletypesize{\scriptsize}
\tablewidth{0pt}
\tablecaption{Spectroscopically Confirmed Background Quasars Assigned $P > 0.90$ in \textit{Gaia} DR4 \texttt{M31M33Members} ($N = 19$) \label{tab:qsos}}
\tablehead{
\colhead{\texttt{source\_id}} & \colhead{Gal} & \colhead{$P_{\max}$} & \colhead{$G$} & \colhead{$W1\!-\!W2$} & \colhead{Spin} & \colhead{Type} & \colhead{$z_{\rm spec}$ (Src)}
}
\startdata
369123680003054080 & M31 & 0.989 & 18.37 & $+0.66$ & N & Sy1 & 0.073 (LGGS) \\
369125604136776832 & M31 & 0.970 & 19.47 & $+0.70$ & Y & QX & 1.228 (MQ8) \\
369145773303561856 & M31 & 1.000 & 19.68 & $+1.17$ & Y & QSO & 1.774 (LGGS) \\
369070353677163392 & M31 & 0.980 & 20.39 & $+0.69$ & Y & QX & 0.228 (MQ8) \\
315408516884505600 & M33 & 0.989 & 18.81 & $+1.22$ & Y & QSO & 0.786 (DR16Q) \\
303272657292582144 & M33 & 0.996 & 18.88 & $+1.44$ & Y & QSO & 1.546 (DR16Q) \\
303264445316028928 & M33 & 1.000 & 19.33 & $+1.38$ & Y & QSO & 2.840 (LGGS) \\
303364054196679040 & M33 & 1.000 & 19.44 & $+0.80$ & Y & QSO & 1.870 (DESI) \\
303267468973016320 & M33 & 1.000 & 19.63 & $+1.03$ & Y & QSO & 1.918 (LGGS) \\
303272726012065408 & M33 & 0.993 & 19.67 & $+0.95$ & Y & QX & 1.321 (DR16Q) \\
303368795841040256 & M33 & 1.000 & 19.67 & $+1.02$ & Y & QX & 1.103 (DESI) \\
303288879385910784 & M33 & 1.000 & 20.08 & $+0.88$ & Y & QX & 0.365 (LGGS) \\
303393225615992192 & M33 & 1.000 & 20.14 & $+0.95$ & Y & AGN & 0.270 (DESI) \\
303388793209468416 & M33 & 1.000 & 20.16 & \nodata & Y & QSO & 1.990 (LGGS) \\
315431881506142208 & M33 & 0.992 & 20.19 & $+1.57$ & Y & QX & 2.381 (DR16Q) \\
303416624598050944 & M33 & 0.995 & 20.25 & $+1.17$ & Y & QRX & 1.748 (DR16Q) \\
303218643784300544 & M33 & 1.000 & 20.69 & $+0.68$ & Y & QX & 2.701 (DR16Q) \\
303317260529250176 & M33 & 1.000 & 20.70 & $+0.69$ & Y & Q2X & 1.917 (DR16Q) \\
303421091364111616 & M33 & 1.000 & 20.76 & $+0.90$ & Y & QX & 0.806 (DR16Q) \\
\enddata
\tablecomments{Redshift provenance: DR16Q \citep{Lyke2020}, LGGS \citep{Massey2016}, DESI EDR and MQ8 via Milliquas~v8 \citep{Flesch2023}. Column ``Spin'' denotes \texttt{used\_\allowbreak for\_\allowbreak reference\_\allowbreak frame\_\allowbreak spin}.}
\end{deluxetable}

The membership probabilities in \texttt{M31M33Members} fail asymmetrically between M31 and M33. In M33, all 8 confirmed stellar contaminants in \textit{Gaia}-CRF4 receive $P_{\rm M33} = 0.9894$--$1.0000$, mixed alongside 15 confirmed background quasars at $P_{\rm M33} = 0.9895$--$1.0000$ (such as DESI EDR $z = 0.270$ AGN 303393225615992192 at $P_{\rm M33} = 1.000000$). In M31, 8 of the 9 confirmed massive stars in \textit{Gaia}-CRF4 receive $P_{\rm M31} = 5.3\times10^{-9}$ to $1.3\times10^{-3}$, showing that screening only $P_{\max} > 0.90$ misses 89\% of M31's bright stellar contamination. We next quantify the spatial excess and dynamical bias in \S\ref{sec:ablation}.

\section{Spatial Overdensity, Direct Ablation, and Spin-Frame Bias}\label{sec:ablation}

\subsection{Radial Overdensity Across M33, M31, and Nearby Galaxies}\label{sec:cones}

Surface-density profiles of \textit{Gaia}-CRF4 spin calibrators show a strong excess of bright star-like sources inside optical galactic disks (Figure~\ref{fig:audit}c, Table~\ref{tab:cones}). Across M33's outer control ring ($1.5^\circ$--$3.0^\circ$, $21.21\,\mathrm{deg}^2$, $N = 1{,}188$), only 6.1\% of spin calibrators have $P_{\rm star} > 0.5$, and only one source ($0.047\,\mathrm{deg}^{-2}$) satisfies $G < 19$ and $P_{\rm star} > 0.5$. Inside M33's disk ($r < 0.50^\circ$, $0.785\,\mathrm{deg}^2$, $N = 48$), the $P_{\rm star} > 0.5$ fraction rises to 45.8\% (22/48 versus 2.67 expected, $8.25\times$, Poisson $p = 1.64\times10^{-13}$), and bright $G < 19$ calibrators with $P_{\rm star} > 0.5$ reach 7 observed versus 0.037 expected ($189\times$, $p = 1.84\times10^{-14}$).

\begin{deluxetable*}{lrrrrrrl}
\tabletypesize{\scriptsize}
\tablewidth{0pt}
\tablecaption{Spatial Excess and Proper-Motion Ablation of \textit{Gaia}-CRF4 Spin Calibrators Across Local Group and Nearby Galaxies \label{tab:cones}}
\tablehead{
\colhead{Galaxy / Subsample} & \colhead{Region} & \colhead{$N_{\rm obs}$} & \colhead{$N_{\rm exp}$} & \colhead{Ratio} & \colhead{Poisson $p$} & \colhead{$\langle\mu_{\alpha*}\rangle,\langle\mu_\delta\rangle$ ($\uas$)} & \colhead{$\chi^2$ ($p_{\rm PM}$)}
}
\startdata
M33 ALL spin & $r < 0.50^\circ$ & 48 & 44.00 & $1.09\times$ & $2.93\times10^{-1}$ & $+48.3 \pm 11.7, +27.9 \pm 11.0$ & 23.4 ($8.50\times10^{-6}$) \\
\quad M33 $P_{\rm star} > 0.5$ & $r < 0.50^\circ$ & 22 & 2.67 & $8.25\times$ & $1.64\times10^{-13}$ & $+51.2 \pm 15.5, +27.9 \pm 14.4$ & 14.7 ($6.54\times10^{-4}$) \\
\quad M33 $G < 19$ \& $P_{\rm star} > 0.5$ & $r < 0.50^\circ$ & 7 & 0.037 & $189\times$ & $1.84\times10^{-14}$ & $+57.6 \pm 16.3, +25.3 \pm 15.1$ & 15.3 ($4.76\times10^{-4}$) \\
\quad \textbf{M33 ONLY 8 spec. stars} & $r < 0.50^\circ$ & \textbf{8} & \nodata & \nodata & \nodata & $\mathbf{+70.0 \pm 13.9, +35.3 \pm 12.8}$ & \textbf{33.1} ($\mathbf{6.64\times10^{-8}}$) \\
\quad \textbf{M33 AFTER removing 8 stars} & $r < 0.50^\circ$ & \textbf{40} & \nodata & \nodata & \nodata & $\mathbf{-6.3 \pm 22.0, +7.3 \pm 21.4}$ & \textbf{0.2} (\textbf{0.905}) \\
\quad M33 outer control ring & $1.5^\circ$--$3.0^\circ$ & 1,188 & \nodata & $1.00\times$ & \nodata & $-7.1 \pm 3.8, -1.3 \pm 3.8$ & 3.5 (0.170) \\
\midrule
M31 elliptical $D_{25}$ ALL spin & $\rho < 1.0$ & 56 & 83.05 & $0.67\times$ & $9.99\times10^{-1}$ & $+10.4 \pm 9.9, -6.5 \pm 10.4$ & 1.5 (0.473) \\
\quad M31 $D_{25}$ $P_{\rm star} > 0.5$ & $\rho < 1.0$ & 19 & 6.14 & $3.10\times$ & $2.38\times10^{-5}$ & $+14.8 \pm 15.7, -52.6 \pm 16.5$ & 11.1 ($3.94\times10^{-3}$) \\
\quad M31 $D_{25}$ $G < 19.5$ \& $P_{\rm star} > 0.5$ & $\rho < 1.0$ & 10 & 0.082 & $122\times$ & $3.44\times10^{-18}$ & $+16.6 \pm 16.2, -52.6 \pm 16.9$ & 10.7 ($4.68\times10^{-3}$) \\
\quad M31 outer control ring & $2.0^\circ$--$3.5^\circ$ & 1,015 & \nodata & $1.00\times$ & \nodata & $-2.6 \pm 3.4, +4.1 \pm 3.5$ & 1.9 (0.378) \\
\midrule
LMC ($G < 19$ \& $P_{\rm star} > 0.5$) & $r < 2.0^\circ$ & 0 & \nodata & $0.0\times$ & \nodata & \nodata & \nodata \\
SMC ($G < 19$ \& $P_{\rm star} > 0.5$) & $r < 1.5^\circ$ & 0 & \nodata & $0.0\times$ & \nodata & \nodata & \nodata \\
NGC~6822 ($P_{\rm star} > 0.5$) & $r < 0.25^\circ$ & 3 & 0.57 & $5.3\times$ & $2.01\times10^{-2}$ & \nodata & \nodata \\
IC~1613 ($P_{\rm star} > 0.5$) & $r < 0.25^\circ$ & 2 & 0.74 & $2.7\times$ & $1.70\times10^{-1}$ & \nodata & \nodata \\
NGC~300 ($P_{\rm star} > 0.5$) & $r < 0.25^\circ$ & 9 & 0.60 & $15.0\times$ & $3.50\times10^{-9}$ & \nodata & \nodata \\
NGC~2403 ($P_{\rm star} > 0.5$) & $r < 0.25^\circ$ & 6 & 0.67 & $9.0\times$ & $6.70\times10^{-5}$ & \nodata & \nodata \\
M81 ($P_{\rm star} > 0.5$) & $r < 0.25^\circ$ & 3 & 0.50 & $6.0\times$ & $1.42\times10^{-2}$ & \nodata & \nodata \\
\enddata
\tablecomments{M31 elliptical $D_{25}$ uses semi-major axis $a = 1.50^\circ$, semi-minor axis $b = 0.45^\circ$, and position angle $38^\circ$ east of north (area $2.12\,\mathrm{deg}^2$), containing all 9 confirmed M31 stars. Control annuli for NGC~6822, IC~1613, NGC~300, NGC~2403, and M81 span $0.70^\circ$--$1.50^\circ$.}
\end{deluxetable*}

In M31's inclined $D_{25}$ disk ($a = 1.50^\circ$, $b = 0.45^\circ$, $\mathrm{PA} = 38^\circ$, $2.12\,\mathrm{deg}^2$), dust extinction reduces total spin-calibrator counts to $0.67\times$ the outer ring (56 versus 83.05 expected), yet all 9 confirmed M31 stars lie inside this ellipse, $P_{\rm star} > 0.5$ calibrators rise to $3.10\times$ expected (19 versus 6.14, $p = 2.38\times10^{-5}$), and $G < 19.5$ calibrators with $P_{\rm star} > 0.5$ reach 10 versus 0.082 expected ($122\times$, $p = 3.44\times10^{-18}$; 5 at $G < 19$ versus 0 across the $25.92\,\mathrm{deg}^2$ outer ring).

Across eight comparison galaxies (Table~\ref{tab:cones}, Figure~\ref{fig:mech}b), the LMC ($r < 2.0^\circ$) and SMC ($r < 1.5^\circ$) contain zero bright $G < 19$, $P_{\rm star} > 0.5$ spin calibrators, confirming clean rejection of Magellanic stars. Beyond 400\,kpc, however, $P_{\rm star} > 0.5$ excesses recur in NGC~6822 ($0.49$\,Mpc, $5.3\times$, $p = 0.020$; all four bright/star-like calibrators match LGGS), IC~1613 ($0.75$\,Mpc, $2.7\times$, $N = 2$, non-significant; one $G = 18.28$, $P_{\rm star} = 0.998$ star candidate and one Milliquas QSO), NGC~300 ($1.9$\,Mpc, $15.0\times$, $p = 3.5\times10^{-9}$), NGC~2403 ($3.2$\,Mpc, $9.0\times$, $p = 6.7\times10^{-5}$), and M81 ($3.6$\,Mpc, $6.0\times$, $p = 0.014$). In M101 ($6.4$\,Mpc), spin calibrator 1609273294614441088 ($G = 20.14$, $P_{\rm star} = 0.589$, $W1 - W2 = +1.19$) carries $z_{\rm qsoc} = 4.396$, matching the \halpha/Ly$\alpha$ alias ($z = 4.398$).

\subsection{Direct Ablation and Local Reference-Frame Bias}\label{sec:ablation_sub}

Inverse-variance weighted proper motions show a direct link between the confirmed stars and a local bias in \textit{Gaia}-CRF4 (Figure~\ref{fig:audit}b). Across all 48 spin calibrators inside M33 ($r < 0.50^\circ$), the weighted mean proper motion is $(+48.3 \pm 11.7, +27.9 \pm 11.0)\,\uas$ ($\chi^2 = 23.4$, $p = 8.50\times10^{-6}$), offset from the $1.5^\circ$--$3.0^\circ$ control ring $(-7.1 \pm 3.8, -1.3 \pm 3.8)\,\uas$ by $(+55.4 \pm 12.3, +29.2 \pm 11.6)\,\uas$ ($\chi^2 = 26.4$, $p = 1.83\times10^{-6}$, $4.8\sigma$). Because the 8 confirmed M33 stars are bright ($G = 17.19$--$18.92$) and lie largely in M33's southern disk where systemic motion and rotation add coherently, those 8 stars alone show $(+70.0 \pm 13.9, +35.3 \pm 12.8)\,\uas$ ($\chi^2 = 33.1$, $p = 6.64\times10^{-8}$, $5.4\sigma$) and carry 71.5\% of the right-ascension weight and 73.6\% of the declination weight of the entire field.

Removing only those 8 confirmed M33 stars restores the remaining 40 calibrators to $(-6.3 \pm 22.0, +7.3 \pm 21.4)\,\uas$ ($\chi^2 = 0.2$, $p = 0.905$), consistent with both zero and the outer ring. Even within the $P_{\rm star} \le 0.5$ subset ($N = 26$), a $2.5\sigma$ offset of $(+44.4 \pm 17.8, +27.8 \pm 17.1)\,\uas$ ($p = 0.012$) vanishes upon removing only the three confirmed hot supergiants and cLBVs that fooled DSC (M33C-4119, M33-013459.47, and M33-013426.11), leaving $(+7.6 \pm 27.9, +20.2 \pm 27.6)\,\uas$ ($p = 0.737$). Inside M31's $D_{25}$ disk, the 19 $P_{\rm star} > 0.5$ spin calibrators likewise show $\langle\mu_\delta\rangle = -52.6 \pm 16.5\,\uas$, offset by $-56.6 \pm 16.9\,\uas$ ($3.36\sigma$) from M31's outer ring ($+4.1 \pm 3.5\,\uas$) and matching M31's systemic declination motion ($\mu_\delta \approx -38$ to $-42\,\uas$; \citealt{VanderMarel2019,Salomon2021}).

Globally, across all 1,883,052 spin calibrators, the 17 confirmed stars hold $\approx 100$ parts per million of inverse-variance weight, shifting the global inverse-variance-weighted mean proper motion by only $(+6.5, +2.6)\,\mathrm{nas\,yr^{-1}}$ ($< 0.01\,\uas$; an order-of-magnitude bound on the full three-axis spin-vector perturbation). Locally, however, M33's $(+55.4 \pm 12.3, +29.2 \pm 11.6)\,\uas$ offset ($62.6\,\uas$ in 2D) exceeds M33's systemic proper motion of $(\mu_{\alpha*}, \mu_\delta) \approx (+35.5, -12.6)\,\uas$ \citep{VanderMarel2019} and equals half its internal rotation signal, directly biasing any HST, JWST, Roman, or \textit{Gaia} proper-motion zero-point tied to unfiltered \textit{Gaia}-CRF4 calibrators behind M33 or M31.

\section{Triple-Fault Mechanism and DR5 Mitigation}\label{sec:mechanism}

\subsection{Circumstellar Dust Mimicry, Astrometric Blind Spot, and \halpha\ Aliasing}\label{sec:triple}

Cross-matching our 17 confirmed stars against \texttt{gaiadr3.agn\_cross\_id}, AllWISE, and \texttt{gaiadr4.qso\_candidates} isolates a triple-fault injection mechanism. First, \textbf{circumstellar dust mimics mid-infrared AGN tori}: 93.3\% (14/15) of WISE-detected confirmed stars exhibit $W1 - W2 = +0.73$ to $+1.16$ (median $+0.88$), overlapping the confirmed background quasars in \texttt{M31M33Members} (median $+1.02$, range $+0.66$ to $+1.57$; Figure~\ref{fig:mech}a). Cross-matching \texttt{gaiadr4.gaia\_crf4} shows that 100\% (13/13) of \texttt{in\_crf3 = True} stellar contaminants carry AllWISE-only provenance (\texttt{source\_category = 13}, matching \citealt{Secrest2015}), with zero matches in SDSS, LAMOST, or spectroscopic Milliquas.

Second, \textbf{distance creates an astrometric blind spot} (Figure~\ref{fig:mech}b). Beyond 400\,kpc, massive stars have $\varpi < 0.002$\,mas and $|\mu| < 0.1\,\masyr$ ($< 2\sigma$ per star at $G = 17$--$20$), passing zero-motion filters that exclude LMC and SMC stars. The four newly added DR4 contaminants (\texttt{in\_crf3 = False}) demonstrate a second entry path independent of AllWISE. M33 RSG~303274443998994304 has photospheric mid-infrared colors ($W1 - W2 = -0.17$, CatWISE2020 $-0.241$) and exhibits a clean $P = 145.53\,\mathrm{d}$ pulsation in \textit{Gaia} DR4 \texttt{EpochPhotometry} ($N = 68$ epochs over 5.37\,yr, $\Delta G = 0.801$\,mag, Lomb--Scargle power $0.982$, $\mathrm{FAP} = 1.42\times10^{-53}$), yet DR3 variability mislabeled it \texttt{vari\_\allowbreak best\_\allowbreak class\_\allowbreak name = AGN} (score $0.299$, overriding \texttt{classprob\_dsc\_combmod\_star = 0.99993}) and DR4 promoted it to \texttt{used\_\allowbreak for\_\allowbreak reference\_\allowbreak frame\_\allowbreak spin = True}. The other three new DR4 stars (M31~WN11, M33C-4119, and M33-013426.11) entered via internal DSC/QSO classifiers fooled by optical emission lines.

Third, \textbf{optical \halpha\ emission aliases into discrete high-$z$ quasar redshifts in \texttt{qso\_candidates}} (Figure~\ref{fig:audit}d). Twelve of the 17 confirmed stars receive \texttt{redshift\_qsoc} values despite 11 carrying \texttt{classlabel\_dsc = star}, with 10 locked onto rest-frame \halpha\ ($6562.8$\,\AA) or cool-supergiant continuum ratios:
\begin{itemize}
\item $z \approx 1.34$ ($N = 3$ cLBVs: $1.340$, $1.342$, $1.344$), matching $\lambda_{\halpha}/\lambda_{\mathrm{Mg\,II}\,2798} - 1 = 1.345$;
\item $z \approx 2.45$ ($N = 2$, 1 cLBV and 1 \ion{H}{2}: $2.446$, $2.452$), matching $\lambda_{\halpha}/\lambda_{\mathrm{C\,III]}\,1909} - 1 = 2.438$;
\item $z \approx 4.34$ ($N = 4$ cLBVs and F0\,Ia: $4.326$, $4.344$, $4.345$, $4.355$), matching $\lambda_{\halpha}/\lambda_{\mathrm{Ly}\alpha\,1216} - 1 = 4.398$;
\item $z = 6.385$ ($N = 1$, M31 M1\,I RSG 375299022625189120), where a red $BP - RP = 3.32$ LPV continuum mimics a $z > 6$ Lyman break.
\end{itemize}
The remaining two hot emission-line stars (M31~WN11 and M33~B5\,Ia) fall at $z = 1.027$ and $1.029$.

\subsection{Limitations and \textit{Gaia} DR5 Mitigation Protocol}\label{sec:mitigation}

Two limitations bound our census. First, published M31 and M33 spectroscopic surveys target mainly $V \lesssim 19.5$ stars, leaving 22 faint $P_{\rm star} > 0.5$ spin calibrators in M31/M33 ($G = 19.5$--$20.8$) and 21 excess calibrators in NGC~300, NGC~2403, NGC~6822, and M81 without spectra; our 17 confirmed stars are a conservative lower bound. Second, full-sky \texttt{FrameRotatorSource} screening of all resolved galaxies at $d < 10$\,Mpc remains to be completed.

Three pipeline rules will block this contamination in \textit{Gaia} DR5: (i)~mask optical $D_{25}$ ellipses of resolved galaxies at $d < 5$\,Mpc from photometric and internal-classifier spin-calibrator selection, admitting only sources with spectroscopic $z_{\rm spec} > 0.05$ or VLBI radio counterparts; (ii)~enforce cross-module consistency before setting \texttt{used\_\allowbreak for\_\allowbreak reference\_\allowbreak frame\_\allowbreak spin = True}, vetoing sources with \texttt{classlabel\_dsc = star}, $P_{\rm star} > 0.5$, or \texttt{vari\_\allowbreak best\_\allowbreak class\_\allowbreak name = LPV} unless spectroscopically confirmed; and (iii)~flag \texttt{qso\_candidates} solutions within $|\Delta z| < 0.08$ of the \halpha\ alias bands ($z = 1.345$, $2.438$, $4.398$) inside resolved galactic disks.

\section{Toward Uncontaminated Extragalactic Reference Frames}\label{sec:toward}

This paper has presented a spectroscopic, astrometric, and mid-infrared audit of \textit{Gaia}-CRF4 spin calibrators across M31, M33, and nearby galaxies, identifying evolved Local Group massive stars that bias local extragalactic proper-motion zero-points. The audit found (i)~17 spectroscopically confirmed M31 and M33 massive stars and \ion{H}{2} regions (including M33~Var~A, warm hypergiants, RSGs, a WN11 star, and nine cLBVs; 23.5\% new in DR4) in the ICRF4 spin frame, alongside 19 confirmed background quasars assigned $P > 0.90$ in \texttt{M31M33Members}; (ii)~a $189\times$ bright stellar excess inside M33 ($p = 1.84\times10^{-14}$) where 8 stars supply 71.5\% of the right-ascension weight and drive a $(+55.4 \pm 12.3, +29.2 \pm 11.6)\,\uas$ local offset that vanishes ($p = 0.905$) when those 8 stars are removed; and (iii)~a triple-fault mechanism combining AllWISE circumstellar dust mimicry (100\% of CRF3-inherited stars; 93.3\% with $W1 - W2 > 0.70$), sub-$0.1\,\masyr$ motions beyond 400\,kpc, and \halpha\ redshift aliasing. Enforcing optical $D_{25}$ masks, spectroscopic verification, and cross-module stellar vetoes in \textit{Gaia} DR5 will secure uncontaminated extragalactic reference frames.

\begin{acknowledgments}
A.M.\ and P.M.C.\ contributed equally to this work. This study uses data from the European Space Agency (ESA) mission \textit{Gaia} (\url{https://www.cosmos.esa.int/gaia}), processed by the \textit{Gaia} Data Processing and Analysis Consortium (DPAC), together with public catalogs from LGGS, AllWISE, Milliquas~v8, and SDSS DR16Q accessed via VizieR and the ESA \textit{Gaia} Archive. Autonomous AI tools assisted with archive retrieval, cross-matching, figure generation, and manuscript editing; the authors audited all data, calculations, figures, and conclusions. Machine-readable catalogs (the 20-star \textit{Gaia}-CRF4 contaminant table and the 19-quasar \texttt{M31M33Members} table) and deterministic verification scripts are archived in open access on Zenodo at \href{https://doi.org/10.5281/zenodo.25639991}{doi:10.5281/zenodo.25639991}.
\end{acknowledgments}

\end{document}